\documentclass[twoside,twocolumn,9pt]{article}
\usepackage{extsizes}
\usepackage[super,sort&compress,comma]{natbib} 
\IfFileExists{mhchem.sty}{\usepackage[version=3]{mhchem}}{}
\usepackage[left=1.5cm, right=1.5cm, top=1.785cm, bottom=2.0cm]{geometry}
\usepackage{balance}
\usepackage{mathptmx}
\usepackage{sectsty}
\usepackage{graphicx} 
\usepackage{lastpage}
\usepackage[format=plain,justification=justified,singlelinecheck=false,font={stretch=1.125,small,sf},labelfont=bf,labelsep=space]{caption}
\usepackage{float}
\usepackage{fancyhdr}
\usepackage{fnpos}
\usepackage[english]{babel}
\addto{\captionsenglish}{%
  
}
\usepackage{array}
\usepackage{droidsans}
\usepackage{charter}
\usepackage[T1]{fontenc}
\usepackage[usenames,dvipsnames]{xcolor}
\usepackage{setspace}
\usepackage[compact]{titlesec}
\usepackage[hidelinks]{hyperref}
\usepackage{siunitx}

\usepackage{epstopdf}

\definecolor{cream}{RGB}{222,217,201}

\usepackage{amsmath,amssymb,soul,adjustbox}
\newif\ifshowfigures
\showfigurestrue
\newcommand{\manuscriptfigure}[2][]{%
\ifshowfigures\includegraphics[#1]{#2}\else
\fbox{\parbox[c][25mm][c]{0.85\linewidth}{\centering\small\ttfamily\detokenize{#2}}}\fi}
\begin{document}

\pagestyle{fancy}
\thispagestyle{plain}
\fancypagestyle{plain}{
\renewcommand{\headrulewidth}{0pt}
}

\makeFNbottom
\makeatletter
\renewcommand\LARGE{\@setfontsize\LARGE{15pt}{17}}
\renewcommand\Large{\@setfontsize\Large{12pt}{14}}
\renewcommand\large{\@setfontsize\large{10pt}{12}}
\renewcommand\footnotesize{\@setfontsize\footnotesize{7pt}{10}}
\makeatother

\renewcommand{\thefootnote}{\fnsymbol{footnote}}
\renewcommand\footnoterule{\vspace*{1pt}%
\color{cream}\hrule width 3.5in height 0.4pt \color{black}\vspace*{5pt}} 
\setcounter{secnumdepth}{5}

\makeatletter 
\renewcommand\@biblabel[1]{#1}            
\renewcommand\@makefntext[1]%
{\noindent\makebox[0pt][r]{\@thefnmark\,}#1}
\makeatother 
\renewcommand{\figurename}{\small{Fig.}~}
\sectionfont{\sffamily\Large}
\subsectionfont{\normalsize}
\subsubsectionfont{\bf}
\setstretch{1.125} 
\setlength{\skip\footins}{0.8cm}
\setlength{\footnotesep}{0.25cm}
\setlength{\jot}{10pt}
\titlespacing*{\section}{0pt}{4pt}{4pt}
\titlespacing*{\subsection}{0pt}{15pt}{1pt}

\fancyhf{}
\fancyfoot[LE,RO]{\footnotesize\sffamily\thepage}
\fancyfoot[LO,RE]{\footnotesize\sffamily Nanoscale}
\renewcommand{\headrulewidth}{0pt}
\renewcommand{\footrulewidth}{0pt}
\setlength{\arrayrulewidth}{1pt}
\setlength{\columnsep}{6.5mm}
\setlength\bibsep{1pt}

\makeatletter 
\newlength{\figrulesep} 
\setlength{\figrulesep}{0.5\textfloatsep} 

\newcommand{\topfigrule}{\vspace*{-1pt}%
\noindent{\color{cream}\rule[-\figrulesep]{\columnwidth}{1.5pt}} }

\newcommand{\botfigrule}{\vspace*{-2pt}%
\noindent{\color{cream}\rule[\figrulesep]{\columnwidth}{1.5pt}} }

\newcommand{\dblfigrule}{\vspace*{-1pt}%
\noindent{\color{cream}\rule[-\figrulesep]{\textwidth}{1.5pt}} }

\makeatother

\twocolumn[
  \begin{@twocolumnfalse}
{{\sffamily\bfseries\fontsize{26}{30}\selectfont Nanoscale}\hfill\raisebox{0pt}[0pt][0pt]{\includegraphics[height=55pt]{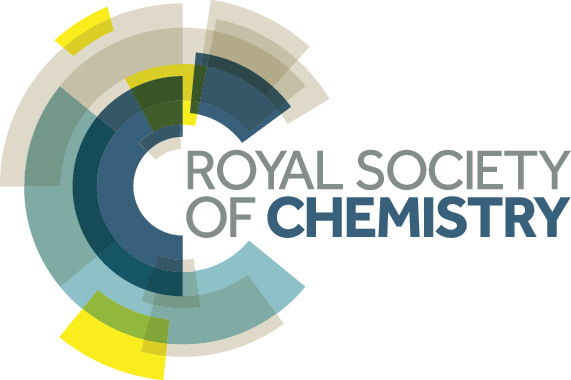}}\\[1ex]
\includegraphics[width=\textwidth]{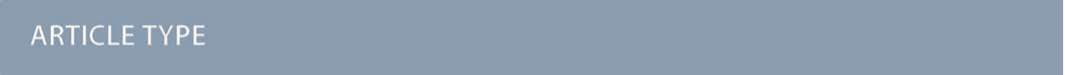}}\par
\vspace{1em}
\sffamily
\begin{tabular}{@{}m{4.5cm} p{\dimexpr\textwidth-4.5cm-2\tabcolsep\relax}@{}}

\includegraphics{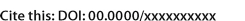} & \noindent\LARGE{\textbf{Observation of terahertz emission due to interband transitions
in narrow-gap carbon nanotubes}} \\
\vspace{0.3cm} & \vspace{0.3cm} \\

& \noindent\large{Irmantas Ka\v{s}alynas\textit{$^{a}$},
	Daniil Pashnev\textit{$^{a \dag}$},
	Aadya Menon\textit{$^{c}$},
	Mikhail Gorbun\textit{$^{b}$},
	Vytautas Janonis\textit{$^{a}$},
	Zhenyu Xu\textit{$^{d}$},
	Esko I. Kauppinen\textit{$^{d}$},
	Aleksandr Saushin\textit{$^{b}$},
	Andrzej Urbanowicz\textit{$^{a}$},
	Polina Kuzhir\textit{$^{\ast b}$},
	Mikhail E. Portnoi\textit{$^{e}$},
	and Georgy Fedorov\textit{$^{b}$}} \\
\includegraphics{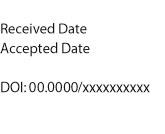} & \noindent\normalsize{Quasimetallic carbon nanotubes (CNTs) that have
curvature-induced bandgaps of several \si{\milli\electronvolt} show great promise for
terahertz technology. One of the possible directions is to employ the
interband transitions for sourcing and detection of terahertz radiation.
In this work we report on observation of THz emission from carbon
nanotube film excited by visible range laser irradiation at room
temperature. Characteristics analysis of the polarized emission spectra
of optically pumped CNT film and direct comparison to that of the same
film heated above room temperature unambiguously revealed that
significant fraction of the emission in the former case occurs due to
interband transitions in quasimetallic carbon nanotubes stimulated by
optical excitation of charge carriers. This contribution is observed for
frequencies up to \SI{7}{\tera\hertz} and is consistent to a giant enhancement of the
probability of optical transitions near the band edges predicted in our
recent work.} \\
\end{tabular}

 \end{@twocolumnfalse} \vspace{0.6cm}

  ]

\renewcommand*\rmdefault{bch}\normalfont\upshape
\rmfamily
\section*{}
\vspace{-1cm}

\footnotetext{\textit{$^{a}$~Department of Optoelectronics, Center for Physical Sciences and Technology (FTMC), Saul\.{e}tekio Ave. 3, LT-10257 Vilnius, Lithuania.}}

\footnotetext{\textit{$^{b}$~Department of Physics and Mathematics, Center for Photonics Sciences, University of Eastern Finland, 80101 Joensuu, Finland.}}

\footnotetext{\textit{$^{c}$~School of Computing, University of Eastern Finland, L\"ansikatu 15, 80110 Joensuu, Finland.}}

\footnotetext{\textit{$^{d}$~Department of Applied Physics, School of Science, Aalto University, Puumiehenkuja 2, 02150 Espoo, Finland.}}

\footnotetext{\textit{$^{e}$~Physics and Astronomy, University of Exeter, Stocker Road, Exeter EX4 4QL, United Kingdom and
Teracan Ltd, United Kingdom.}}

\footnotetext{\textit{$^{\dag}$~(Present address) CENTERA Labs, Institute of High Pressure Physics, Polish Academy of Sciences, Sokołowska 29/37, 01-142 Warsaw, Poland}}

\section{Introduction}

Interband transitions in solids allow for the creation of room
temperature operating emitters and detectors of radiation from mid
infrared to ultraviolet optical ranges. Extending this approach to THz
frequency range is yet to be attained. Quasimetallic carbon nanotubes
(qmCNTs) that have curvature-induced bandgaps of several \si{\milli\electronvolt}\cite{kane1997size,liu2015curvature} show great
promise in this respect.\cite{avouris2008carbon,wang2024advancement,burdanova2021review,wang2018mechanisms,xie2025carbon,xiao2026carbon,kibis2007generation,heshmat2011single} It has been recently pointed out \cite{hartmann2019interband} that the matrix element of dipole
transitions in those 1D narrow-gap semiconductors has giant enhancement
at the band edge and then decays quickly away from the band edge. The
transition matrix element enhancement is due to curvature effects -- the
same effects are responsible for gap opening in quasi-metallic
nanotubes. A strong THz emission peak near the band edge in narrow-gap
carbon nanotubes is expected despite the suppression of the van Hove
singularity, characteristic of one-dimensional systems, due to
electron--hole interaction. This interaction can indeed transfer the
giant oscillator strength to a bright exciton state, whose binding
energy is known to scale with the band gap \cite{hartmann2011excitons}.
Notably, excitonic transitions remain strongly polarized along the
nanotume direction \cite{gao2018continuous}.
For very narrow-gap tubes, the existence of dark excitonic states
suppressing light emission in semiconducting nanotubes is irrelevant, as
their energy also scales with the bang gap, and they lie very close in
energy to the bright state which is therefore almost equally populated
at any realistic temperature.

Previous studies of optically excited CNT films have explored THz generation associated with transient photocurrents and exciton autoionization,\cite{titova2015generation,lim2013terahertz,bagsican2020terahertz} rather than radiative interband transitions across the narrow gaps of quasi-metallic CNTs considered here.

In this work we report on observation of THz emission from carbon
nanotube film excited by NIR laser irradiation at room temperature.
Analysis of the polarization of emission of optically pumped CNT film
and comparison to that of the same film heated above room temperature
allows for estimation of the fraction of the power emitted from the CNT
film due to the interband transitions. It means that an the electron
excited into the conduction band of a quasimetallic band first relaxes
to its bottom and radiates a THz photon recombing with a hole in the top
of valence band. In narrow-bandgap semiconductors, electronic transitions are typically difficult to resolve at room temperature due to the thermal broadening of the carrier occupation distribution funtion. In our case, however, carrier excitation occurs from the vicinity of the Fermi level, which lies deep within the valence band due to p-type doping induced by atmospheric oxygen.\cite{burdanova2019giant, tsapenko2019aerosol} This contribution is observed for frequencies up to \SI{7}{\tera\hertz}. We find that the efficiency of this process is very high
consistently with the prediction of the analytical model developed in
the \cite{hartmann2019interband}. Our result open pathway for creation of novel terahertz
radiation sources based on quasimetallic CNTs.

\section{Experimental}

\subsection{CNT synthesis}
The free-standing CNT film was synthesized via floating catalyst chemical vapor deposition (FCCVD)\cite{reynaud2014aerosol,novikov2025aerosol} using a modified reported procedure. \cite{ding2020high} Ferrocene and thiophene (2 wt.\%, Fe/S molar ratio of 2.5) were dissolved in \SI{10}{\milli\litre} of toluene and injected at \SI{0.6}{\milli\litre\per\hour}. The precursor was vaporized at \SI{130}{\celsius} and carried by H$_2$ (\SI{1.5}{SLM}) and N$_2$ (\SI{10}{SLM}) into the furnace at \SI{1180}{\celsius} for CNT growth. The resulting CNT aerosol was collected via direct patterning deposition onto a membrane filter forming a \SI{1}{\square\centi\metre} film. \cite{xu2025direct} Film thickness was controlled by deposition time.

\subsection{CNT film characterization.}

The CNT film morphology and CNT diameter distribution are described in our previous work.\cite{gorbun2026negative} The CNTs exhibit a broad diameter distribution, with both metallic and semiconducting nanotubes contributing to the film response.

\subsection{Setup description.}

The CNT film, with a thickness of approximately \SI{100}{\nano\metre} and a
visible-range light transmittance of about \SI{70}{\percent}, is suspended over a \SI{4}{\milli\metre} aperture in a \SI{0.2}{\milli\metre}-thick steel plate. A commercial heater
and a temperature sensor are attached to the steel plate using adhesive,
enabling precise control of the CNT film temperature. The film is
located in the focal plane of a collimating parabolic mirror that direct
radiation into the interferometer of the Fourier transfer spectrometer,
detailed description of which is provided in the reference \cite{jakvstas2017electrically}.

\section{Results and discussion}
\subsection{CNT THz emission results}

\begin{figure*}[t]
\centering
\begin{minipage}{.32\textwidth}\manuscriptfigure[width=\linewidth]{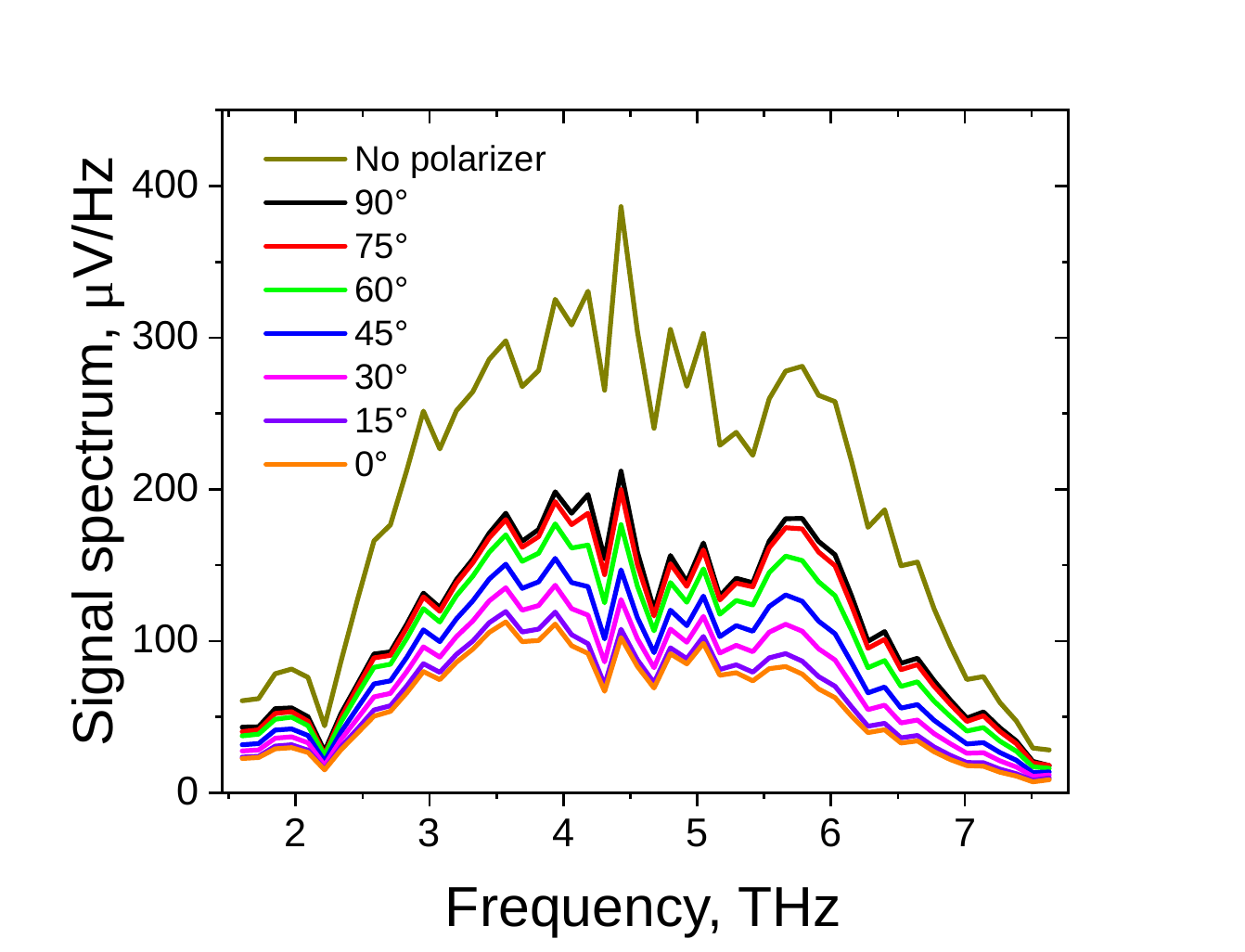}\end{minipage}\hfill
\begin{minipage}{.32\textwidth}\manuscriptfigure[width=\linewidth]{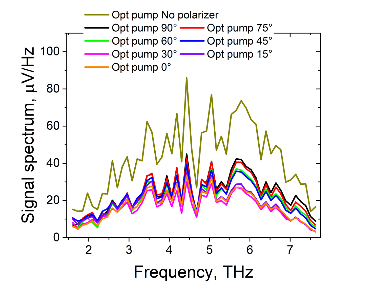}\end{minipage}\hfill
\begin{minipage}{.32\textwidth}\manuscriptfigure[width=\linewidth]{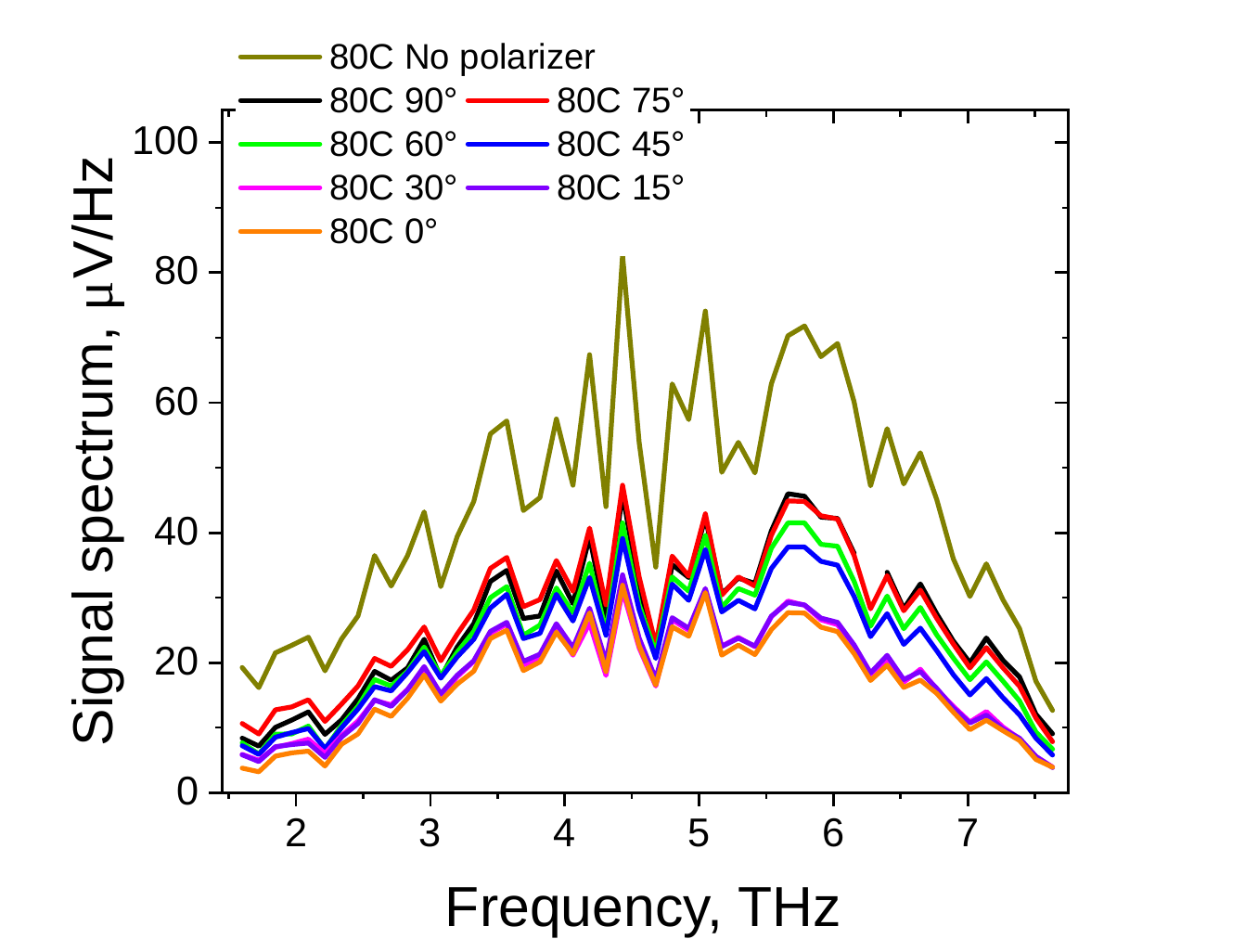}\end{minipage}
\caption{Emission signal spectra of the CNT-film a) at room
temperature without laser illumination (reference) b) under optical
excitation from \SI{800}{\nano\metre} wavelength laser (no external heating) and c)
under thermal heating up to temperature of \SI{80}{\celsius}. Emission spectra
observed through the polarizer set at indicated angles in respect to
polarization of \SI{800}{\nano\metre} wavelength laser.}
\label{fig:emission}
\end{figure*}

The contribution of the interband transitions \(I_{IB}(\omega)\) was
evaluated by analyzing the polarization of the emission of the optically
pumped CNT film.

First, we note that the linearly polarized pump laser radiation is
absorbed mostly by the CNTs that are aligned with the electric field of
laser radiation.\cite{avouris2008carbon} The largest fraction of the energy of absorbed
radiation is further transferred to the CNT crystal lattice and released
via thermal conduction (main channel as discussed in the supplementary
section) and thermal (``black body'') radiation. As the CNT film is
isotropic the thermal radiation is non-polarized. Some fraction of the
absorbed energy can be released through the optical transitions across
the small bandgaps of the quasi-metallic CNTs -- the terahertz interband
transitions.\cite{hartmann2019interband,kibis2007generation} As discussed in the Supplementary section S.2 polarization
of radiation emitted due to the interband transitions is partially
polarized since it correlates with the direction of the CNT that hosts
the upper and lower states of this transition. To analyze the
polarization of the THz emission we used a grid polarizer located by the
optical window of the cooled bolometer.

The as measured emission spectra shown in the figure~\ref{fig:emission} were obtained for
different angles between the allowed direction polarizer and the
electric field of the linearly polarized pump laser. The figure shows
the emission spectra obtained under following conditions. Fig.~\ref{fig:emission}a shows
emission spectra of a non-irradiated suspended CNT film at room
temperature. This is our background or reference signal. Figure~\ref{fig:emission}b shows
the emission spectra under laser illumination (wavelength {\SI{800}{\nano\metre}},
power {\SI{0.5}{\watt}}) after subtracting the reference shown in the Figrue~\ref{fig:emission}a.
Laser was defocused so that the entire film is illuminated. The Figure~\ref{fig:emission}c show emission spectra of the same CNT film heated up to \SI{80}{\celsius} also after subtracting the reference. The
temperature was chosen so that the maximal emission intensity is the
same as that in case of laser illuminated film.

\begin{figure*}[t]
\centering
\begin{minipage}{.32\textwidth}\manuscriptfigure[width=\linewidth]{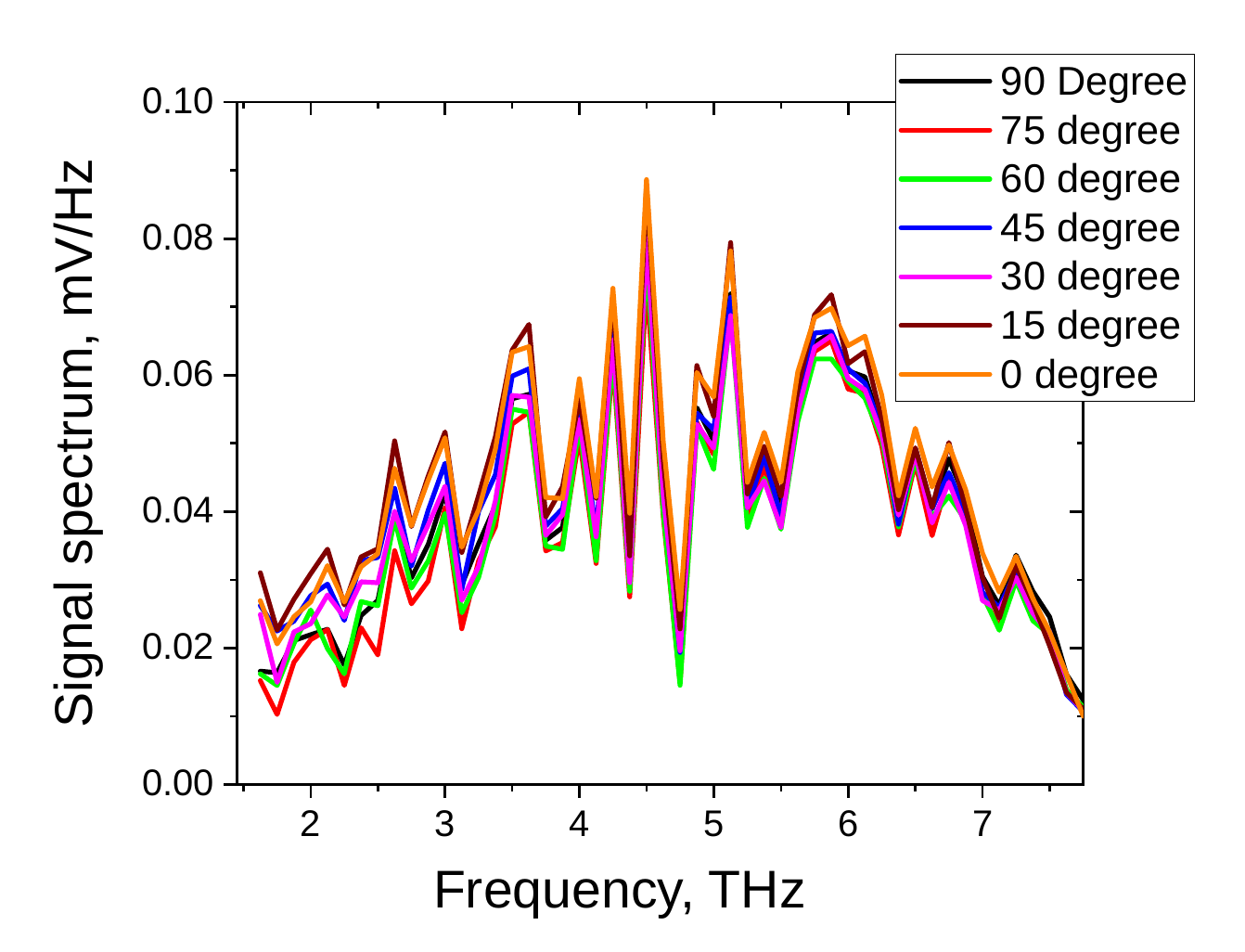}\end{minipage}\hfill
\begin{minipage}{.32\textwidth}\manuscriptfigure[width=\linewidth]{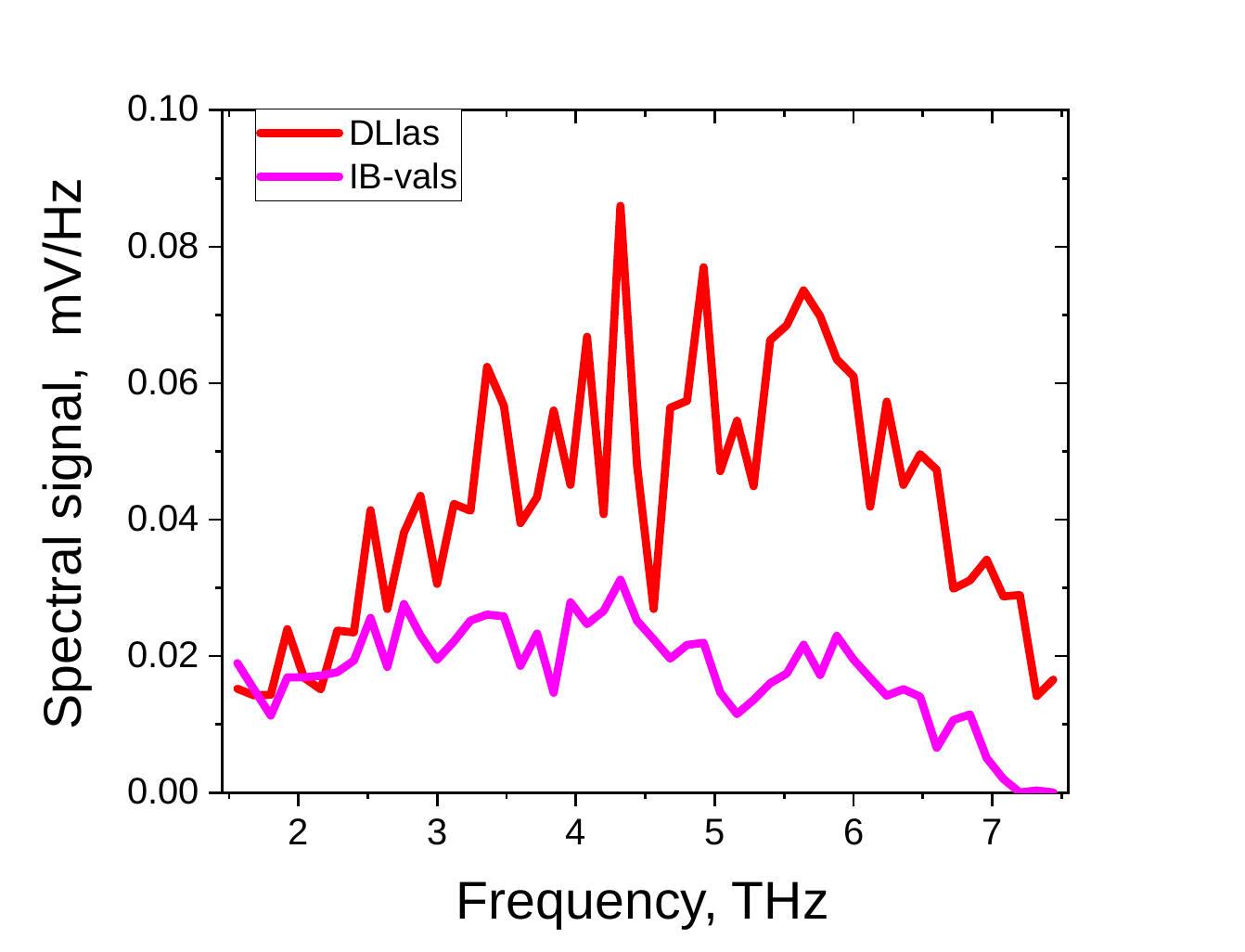}\end{minipage}\hfill
\begin{minipage}{.32\textwidth}\manuscriptfigure[width=\linewidth]{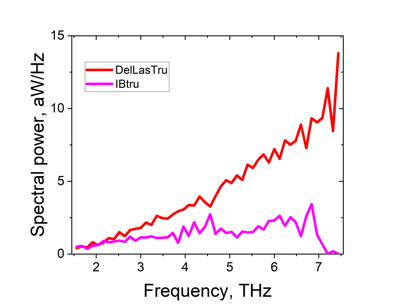}\end{minipage}
\caption{Spectra of optically pumped CNT film a) Polarization sensitive
signal spectra b) interband contribution signal spectrum compared to
that of the optically stimulated emission c) emission power spectrum of
optically pumped CNT film and the interband contribution.}
\label{fig:processed}
\end{figure*}

The data shown in the Figure~\ref{fig:emission} are signal spectra relating the detector
signal to the radiation frequency. They are affected by the sensitivity
of the bolometer to the radiation polarization, polarizer transmission
spectrum and the spectrometer device function affected by the
beamsplitter, internal attenuation, optical windows, etc. In the
following we show how the signal spectra were used to evaluate the
relative contribution of the interband transitions and estimate the
efficiency of this emission channel defined as 
\begin{equation}
\eta \equiv \frac{P_{IB}}{P_{pump}} = \frac{\int_{}^{}{I_{IB}(\omega)d\omega}}{P_{pump}},
\end{equation}
where \emph{P}\textsubscript{pump} of \SI{0.5}{\watt} is optical power of the laser
illuminating the sample. Details of further processing are described in
the Supplementary section.

First, we exclude the spectral contribution of the polarizer and the
polarization sensitivity of the detector used in our spectrometer. To
this end we analyze the polarization evolution of the isotropic thermal
radiation of the heated CNT film. Thus, we obtain signal spectra of
optically excited CNTs one should have obtained with an ideal polarizer
and ideal polarization insensitive detector shown in the figure~\ref{fig:processed}a. At
the next step we use the procedure described in the supplementary
section to separate the contributions of the interband transitions and
thermal radiation in the spectra of optically stimulated CNT film
emission. The result is illustrated in the figure~\ref{fig:processed}b. We see that the
interband transitions account for significant part of the optically
stimulated CNT film emission up to the frequency of about \SI{6}{\tera\hertz}.

Next we use the spectra of the CNT film heated to \SI{80}{\celsius} and the signal
spectra of optically stimulated and thermal emission to calibrate the
interband contribution to the CNT film terahertz range emission and
estimate the efficiency of this emission channel. Power of thermal
radiation emitted from a unit area of an object is known to be emission
\(I_{th}(\nu)\):
\begin{equation}
I_{th}(\nu) = g \cdot A(\nu) \cdot B(T,\nu).
\end{equation}
Where \emph{g} is a geometrical factor defined by the area of the CNT
film region and the view angle from which the radiation is collected and
collimated before entering the spectrometer; \(A(\nu)\) is absorptivity
of the film as a function of frequency and \(B(T,\omega)\) is the ideal
black body thermal emissivity given by the Plank's formula
\begin{equation}
B(T,\nu) = \frac{2h\nu^{3}}{c^{2}} \cdot \left( \exp\left( \frac{h\nu}{kT} \right) - 1 \right)^{- 1}.
\end{equation}
Importantly the factor g is the same for optically stimulated and
thermal emission. The absorption spectrum of the CNT film used in our
experiments was characterized by measuring transmission and reflection
of the film in the frequency range up to \SI{15}{\tera\hertz} (see supplementary
section). We use the averaged value of \SI{30}{\percent}. The spectrum of the
interband contribution intensity is shown in the figure~\ref{fig:processed}c where it is
compared to overall emission spectrum in the relevant frequency range.

Integrating the data in figure~\ref{fig:processed}c and substituting we get a rough
estimation of the interband emission efficiency of
\textasciitilde10\textsuperscript{-6}. This can serve as a very rough
estimation because it does account only for the radiation collimated by
the We note that the major fraction of the power absorbed by the CTN
film is converted into heat due to strong electron-phonon coupling. The
re-emitted energy (both as thermal and interband) accounts for
\textasciitilde$10^{-4}$ of the absorbed power and the rest
is released via thermal conductivity. Better efficiency of interband THz
emission can be achieved using sorted\cite{arnold2006sorting,hersam2008progress,nishide2010sorting} and aligned\cite{chen2025controlled} qm-CNTs with narrow
diameter distribution.

\section*{Conclusions}

We observed partially polarized terahertz emission from a suspended
carbon nanotube film under linearly polarized {\SI{800}{\nano\metre}} excitation at
ambient temperature. After correcting for the polarization response of
the detection system, the optically pumped film exhibited an emission
component correlated with the pump polarization. The polarization
contrast supports the assignment of this component to interband
recombination across the curvature-induced gaps of quasimetallic
nanotubes. The inferred interband contribution accounts for a
substantial fraction of the measured emission below approximately {\SI{6}{\tera\hertz}},
consistent with the predicted enhancement of optical transitions near
the band edges.

The estimated ratio of collected interband THz power to incident
optical pump power was of order $10^{-6}$ in the present geometry.
Heat-transport modelling indicates that most of the absorbed pump power
is conducted to the film support. Increasing the fraction of
quasimetallic nanotubes \cite{arnold2006sorting}, aligning them with the pump polarization \cite{he2016wafer} and
narrowing their diameter distribution \cite{iakovlev2020fine, hussain2020scalable} offer routes to increasing the
interband contribution and controlling its spectrum. These results
establish a basis for developing optically driven THz emitters from
narrow-gap carbon nanotubes.

\section*{Author contributions}
All authors contributed to formal analysis and investigation.
I. K. contributed to conceptualization, methodology, validation, original draft writing, review and editing, project administration and funding acquisition. 
D. P. contributed to methodology, writing—original draft, and data curation. 
A. M. contributed to methodology, visualization, writing—original draft, and data curation. 
M. G. and  V. J. contributed to methodology, visualization, and data curation. 
Z. X. and A. S. contributed to methodology and resources. 
E. I. K. contributed to conceptualization, writing—review and editing, and resources. 
A. U. contributed to methodology. 
P. K. and M. P. contributed to conceptualization, writing—review and editing, project administration, and funding acquisition. 
G. F. contributed to conceptualization, methodology, validation, original draft writing, review and editing, project administration and funding acquisition.

\section*{Conflicts of interest}
There are no conflicts to declare

\section*{Data availability}
Data for this article, including emission spectra of the CNT film are available at zenodo repository at https://doi.org/10.5281/zenodo.24694690.
\section*{Acknowledgements}
The work was supported by the Research Council of Finland Flagship Programme PREIN, decision 368653 and EU Horizon 2024 MSCA project 101236439 (HERMES). We acknowledge the financial support of the Finnish Ministry of Education and Culture through the PREIN/I-DEEP doctoral pilot (VN/3137/2024-OKM-4).

\bibliographystyle{rsc}
\bibliography{references}

\clearpage
\onecolumn
\titlespacing*{\subsection}{0pt}{15pt}{2pt}
\raggedbottom
\renewcommand{\topfigrule}{}
\renewcommand{\botfigrule}{}
\renewcommand{\dblfigrule}{}
\setcounter{section}{0}
\renewcommand{\thesection}{S}
\renewcommand{\thesubsection}{S.\arabic{subsection}}
\renewcommand{\thesubsubsection}{\thesubsection.\arabic{subsubsection}}
\renewcommand{\theHsection}{supplementary}
\renewcommand{\theHsubsection}{supplementary.\arabic{subsection}}
\renewcommand{\theHsubsubsection}{\theHsubsection.\arabic{subsubsection}}
\setcounter{equation}{0}
\renewcommand{\theequation}{S.\arabic{equation}}
\renewcommand{\theHequation}{supplementary.\arabic{equation}}
\setcounter{figure}{0}
\renewcommand{\thefigure}{S\arabic{figure}}
\renewcommand{\theHfigure}{supplementary.\arabic{figure}}
\section{Supplementary Information}
\label{sec:supplementary}

\subsection{Evaluation of the interband contribution based on the
as-measured spectra}
\label{sec:s-interband}

\begin{minipage}{\linewidth}
\manuscriptfigure[width=0.15\linewidth]{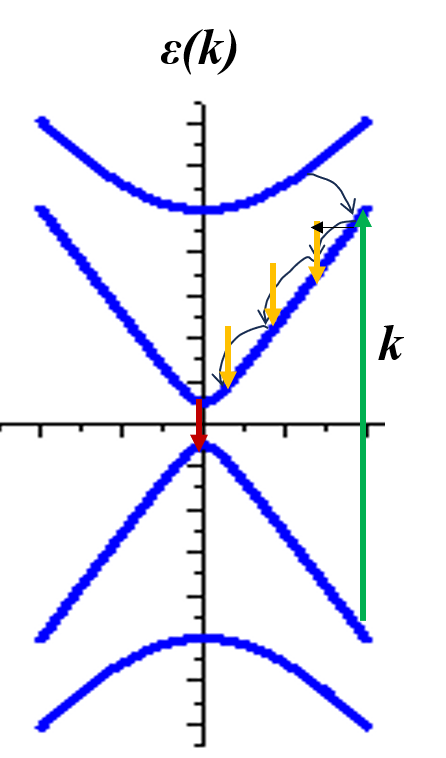}
\captionof{figure}{Carrier relaxation and interband THz emission in a quasimetallic CNT.}
\label{fig:s-relaxation}
\end{minipage}
As shown in the diagram in the Figure~\ref{fig:s-relaxation}, an electron, excited by the
laser photon relaxes back giving away its energy to optical and
longitudinal phonons heating the CNT crestal lattice. Emission of THz
photon via the interband transition takes place if the electron relaxes
to the conduction band bottom in the quasimetallic CNT. Assuming that
energy of this photon is approximately equal to
\emph{E}\textsubscript{IB} = \SI{15}{\milli\electronvolt}, while energy of the pump photon is
about \emph{E}\textsubscript{AB} = \SI{1.5}{\electronvolt}. As there is just one third of
metallic CNTs in the film the maximal power \emph{P}\textsubscript{IB}
released via the interband transitions is
\begin{equation}
\label{eq:s-interband-power}
P_{IB} = P_{AB} \cdot \frac{1}{3} \cdot \frac{E_{IB}}{E_{AB}},
\end{equation}
from where get that
\begin{equation}
\label{eq:s-interband-limit}
\frac{P_{IB}}{P_{AB}} \lesssim \SI{0.3}{\percent}.
\end{equation}

\subsection{Spectral processing procedure.}
\label{sec:s-processing}

The raw data we obtain is the interferogram, that is dependence of the
detector signal on the coordinate of the FTIR movable mirror U(x). This
we convert to Spectral detector response \(U_{\omega}(\omega)\) (a.u. or
\si[per-mode=symbol]{\volt\per\hertz}) S\textsubscript{DR}(f). For a given frequency the value of
S\textsubscript{DR} is proportional to the spectral density
\(P_{\omega}(\omega)\) of the radiation power entering the spectrometer.
In case of isotropic (non-polarized) radiation, like in case of thermal
radiation of a heated CNT film, we get:
\begin{equation}
\label{eq:s-detector-response}
U_{\omega}(\varphi,\ \omega) = F_{s}(\varphi,\ \omega) \cdot P_{\omega}(\omega),
\end{equation}
where \(F_{s}(\varphi,\ \omega)\) is the device function of the
spectrometer that is defined by the polarizer transmission, detector
sensitivity that may depend on the polarization of incoming radiation,
beamsplitter spectral characteristics, etc. For further consideration it
is worth splitting this function into the polarizer contribution
\(T_{P}(\omega,\ \varphi)\) and that of everything else
\(B_{\omega}(\omega)\):
\begin{equation}
\label{eq:s-response-factors}
F_{\omega}(\omega) = T_{P}(\omega,\ \varphi) \cdot B_{\omega}(\omega).
\end{equation}
We first find the \(T_{P}(\omega,\ \varphi)\) factor for different
polarizer orientation based on the \(U_{\omega}(\varphi,\omega)\) in
case of isotropic thermal radiation of the heated CNT film:
\begin{equation}
\label{eq:s-response-calibration}
F_{s}(\varphi,\ \omega) = \frac{I_{TH}(\varphi,\ \omega)}{I_{TH}(no\ polarizer,\ \omega)}.
\end{equation}
The results are shown in the figure~\ref{fig:s-response} below

\begin{minipage}{\linewidth}
\manuscriptfigure[width=0.45\linewidth]{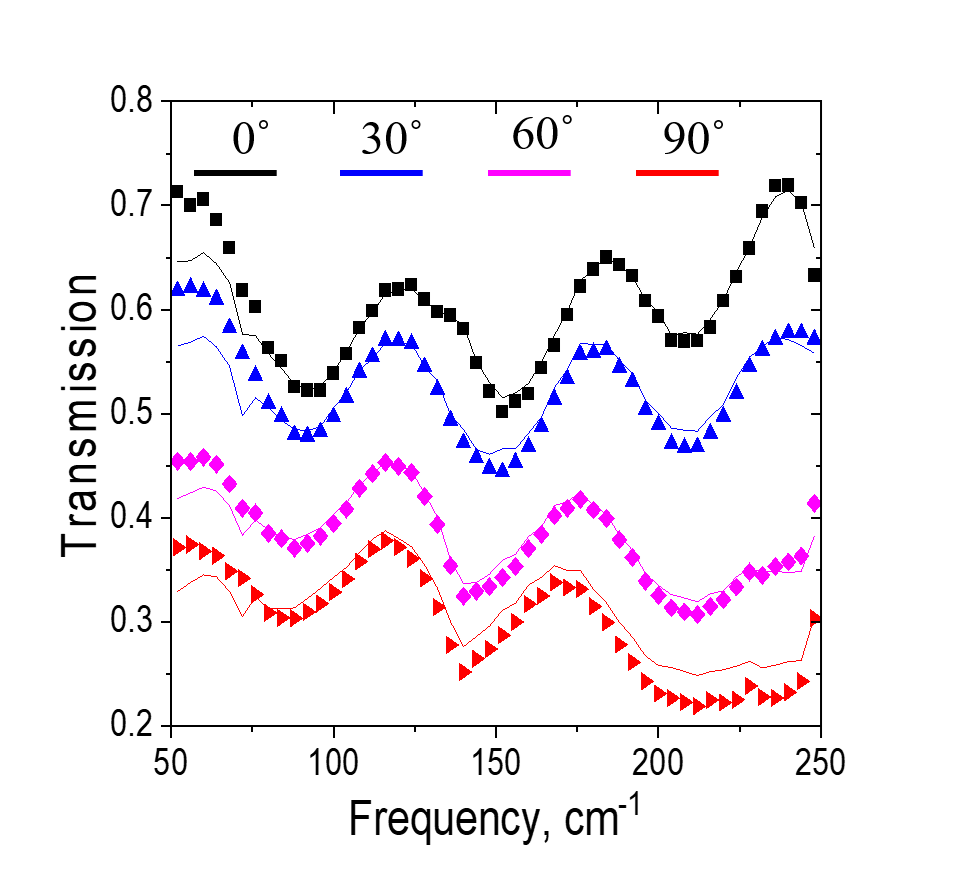}
\captionof{figure}{Polarization-dependent spectral response obtained from thermal emission.}
\label{fig:s-response}
\end{minipage}

As the next step we divide the photoexcited emission spectra by
\(F_{s}(\varphi,\ \omega)\) and subtract the background signal measured
without polarizer. The results are shown in the Figure~\ref{fig:processed} of the main
manuscript

These are signal spectra one should have obtained with an ideal
polarizer and ideal polarization insensitive detector. We the following
arguments to calculate the relative interband contribution to the
overall signal spectrum for optically stimulated emission of the CNT
film.

The energy absorbed by the CNT film is released though three mechanisms:

\begin{enumerate}
\def\labelenumi{\arabic{enumi}.}
\item
  via thermal conductivity,
\item
  via thermal radiation
\item
  via interband transitions
\end{enumerate}

We consider relative intensities of the latter two contributions within
the following approximations.

Linearly polarized laser radiation with intensity
\emph{I}\textsubscript{0} is incident on the CNT film. It interacts with
multiple randomly oriented CNTs in the film. The absorbed power per unit
area is given by the following equation:
\begin{equation}
\label{eq:s-absorbed-power}
I_{ABS} = \frac{1}{2\pi}\int_{0}^{2\pi}{\varepsilon I_{0}\cos^{2}\alpha d\alpha} = \frac{1}{2}\varepsilon I_{0},
\end{equation}
where \(\varepsilon\) is the probability of the radiation being absorbed by
a CNT elongated with the electric field and \(\alpha\) -- the angle
between the direction of the CNT and the laser electric field. In our
case transparency of the film is \SI{70}{\percent}, therefore
\(\frac{1}{2}\varepsilon = 0.3\), since reflectivity of the CNT film is
negligible

The spectral density of the interband radiation emitted by the film
\(I_{IB}(\omega)\) depends on both the frequency and the angle between
the direction of the CNT and the laser electric field; it is
given by
\begin{equation}
\label{eq:s-interband-unpolarized}
I_{IB}(\omega) = \frac{1}{2\pi}\int_{0}^{2\pi}{\varepsilon I_{0}\cos^{2}\alpha\frac{1}{2\pi}\int_{0}^{2\pi}{\mu_{\omega}\cos^{2}\beta}d\beta d\alpha} = \frac{1}{4}\mu_{\omega}\varepsilon I_{0},
\end{equation}
where \(\mu_{\omega} \cdot d\omega\) is the probability of emitting an
interband photon with frequency \(\omega \pm d\omega/2\) by the excited
carrier and \emph{\ensuremath{\beta}} is the angle between the CNT and polarization of
the emitted radiation.

\begin{figure*}[t]
\centering
\begin{minipage}{.48\textwidth}\manuscriptfigure[width=\linewidth]{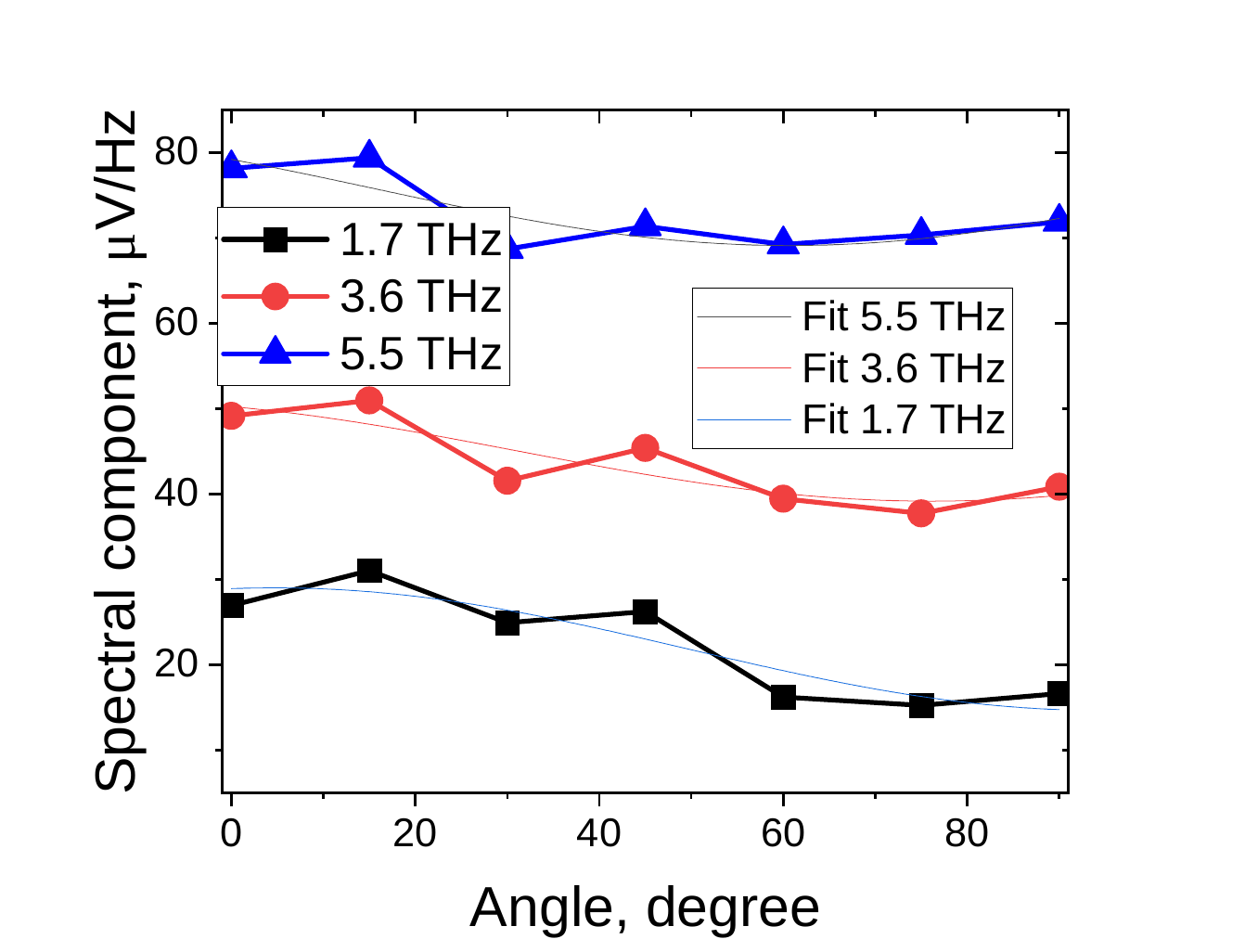}\end{minipage}\hfill
\begin{minipage}{.48\textwidth}\manuscriptfigure[width=\linewidth]{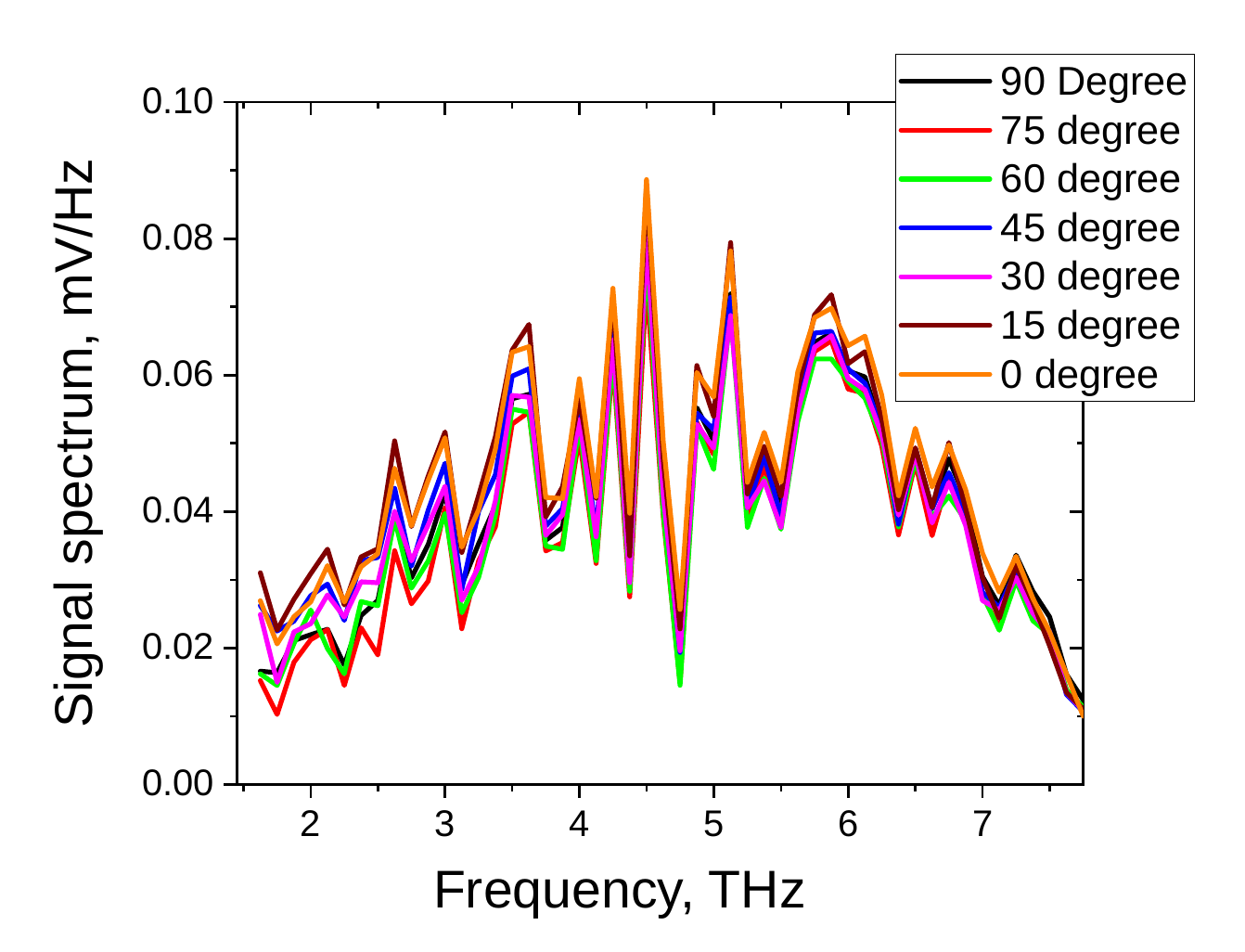}\end{minipage}
\caption{Spectral coefficients obtained from the polarization-dependent fit.}
\label{fig:s-fit}
\end{figure*}

When radiation is going through an ideal polarizer with allowed
direction making an angle \emph{\ensuremath{\varphi}} with the laser electric field, the
spectral density of the interband radiation is given by
\begin{equation}
\label{eq:s-interband-polarized}
\begin{aligned}
I_{IB}(\omega) &= \frac{1}{2\pi}\int_{0}^{2\pi}{\varepsilon I_{0}\cos^{2}\alpha\frac{1}{2\pi}\int_{0}^{2\pi}{\mu_{\omega}\cos^{2}\beta}\cos^{2}(\alpha - \beta + \varphi)d\beta d\alpha} \\
&= \left( \frac{5}{32}\cos^{2}\varphi + {\frac{3}{32}\sin}^{2}\varphi \right)\mu_{\omega}\varepsilon I_{0} \\
&= \frac{\mu_{\omega}\varepsilon I_{0}}{16} \cdot \left( \frac{3}{2} + \cos^{2}\varphi \right).
\end{aligned}
\end{equation}
The spectral density of the thermal radiation \(I_{TH}(\omega)\) is
defined by \(\rho_{\omega} \cdot d\omega\) -- the probability of
emitting a thermal photon with frequency \(\omega \pm d\omega/2\) as
result of a single carrier excitation. Importantly, thermal radiation is
isotropic. Similarly to equations \eqref{eq:s-interband-unpolarized} and \eqref{eq:s-interband-polarized} the spectral density of
thermal radiation will be given by
\begin{equation}
\label{eq:s-thermal-unpolarized}
I_{TH}(\omega) = \frac{1}{2\pi}\int_{0}^{2\pi}{\varepsilon\rho_{\omega}I_{0}\cos^{2}\alpha d\alpha} = \frac{1}{2}\rho_{\omega}\varepsilon I_{0}
\end{equation}
without polarizer and
\begin{equation}
\label{eq:s-thermal-polarized}
I_{TH}(\omega) = \frac{1}{2\pi}\int_{0}^{2\pi}{\varepsilon I_{0}\cos^{2}\alpha\frac{1}{2\pi}\int_{0}^{2\pi}\rho_{\omega}\cos^{2}(\alpha - \beta + \varphi)d\beta d\alpha} = \frac{1}{4}\rho_{\omega}\varepsilon I_{0}
\end{equation}
with polarizer. The overall dependence of the spectral density on
frequency and angle \emph{\ensuremath{\varphi}} will be
\begin{equation}
\label{eq:s-total-emission}
\begin{aligned}
I_{EM}(\omega,\varphi) &= \frac{1}{4}\rho_{\omega}\varepsilon I_{0} + \frac{\mu_{\omega}\varepsilon I_{0}}{16} \cdot \left( \frac{3}{2} + \cos^{2}\varphi \right) \\
&= \frac{1}{4}\rho_{\omega}\varepsilon I_{0} + \frac{{3\mu}_{\omega}\varepsilon I_{0}}{32} + \frac{\mu_{\omega}\varepsilon I_{0}}{16}\cos^{2}\varphi.
\end{aligned}
\end{equation}
We see that the only polarization-sensitive term results from the
interband transitions. The last term in the Eq. \eqref{eq:s-total-emission} depends on the
polarizer orientation. Splitting the \emph{\ensuremath{\varphi}}-dependent and
\emph{\ensuremath{\varphi}}-independent terms we can rewrite the Eq. \eqref{eq:s-total-emission} as
\begin{equation}
\label{eq:s-angular-fit}
I_{EM}(\omega,\varphi) = A(\omega) + B(\omega)\cos^{2}\varphi.
\end{equation}
We find \(A(\omega)\) and \(A(\omega)\) fitting the measured
\emph{\ensuremath{\varphi}}-dependences shown in the figure~\ref{fig:processed}a of the main manuscript with
the above equation. Results are shown in Figure~\ref{fig:s-fit}

Noting that
\(A(\omega) = \frac{1}{4}\rho_{\omega}\varepsilon I_{0} + \frac{{3\mu}_{\omega}\varepsilon I_{0}}{32}\)
and \(B(\omega) = \frac{\mu_{\omega}\varepsilon I_{0}}{16}\) and using this
data can obtain
\begin{equation}
\label{eq:s-probability-ratio}
\frac{\mu_{\omega}}{\rho_{\omega}} = \frac{8B(\omega)}{2A(\omega) - 3B(\omega)}.
\end{equation}
Given that the spectral density of the emitted radiation without
polarizer is total of interband and thermal contributions
\(I_{\omega} = I_{th} + I_{ib} = \frac{1}{2}\rho_{\omega}\varepsilon I_{0} + \frac{1}{4}\mu_{\omega}\varepsilon I_{0}\)
with the ratio \(\frac{\mu_{\omega}}{\rho_{\omega}} = {2I}_{IB}/I_{TH}\)
given by the equation \eqref{eq:s-probability-ratio} we finally get
\begin{equation}
\label{eq:s-interband-spectrum}
I_{ib}(\omega) = I(\omega)\frac{1}{1 + \frac{I_{TH}}{I_{IB}}} = \ I(\omega)\frac{1}{1 + \frac{2A(\omega) - 3B(\omega)}{4B(\omega)}} = I(\omega)\frac{4B(\omega)}{2A(\omega) + B(\omega)}.
\end{equation}
We next fit the shown in the figure \ref{fig:processed} using the above relation and
fitting to get the signal spectra for the the \(A(\omega)\) and
\(B(\omega)\)

\subsection{Heat transport in the optically pumped CNT film}
\label{sec:s-heat}

We estimate the temperature distribution of the optically pumped CNT
film and the relative contributions of thermal conductivity and thermal
radiation to the release of the absorbed energy. The film (thickness t \ensuremath{\approx}
\SI{100}{\nano\metre}) is suspended over a circular aperture of radius R = \SI{2}{\milli\metre} in the
steel plate, and the defocused laser illuminates the entire suspended
region. The absorbed power, Q = \SI{150}{\milli\watt} (Eq. \eqref{eq:s-absorbed-power}), is taken as uniformly
distributed over the film, q = Q/\ensuremath{\pi}R\textsuperscript{2}. Assuming a constant, isotropic
in-plane effective thermal conductivity k\_eff, the steady-state
temperature T(r) satisfies
\begin{equation}
\label{eq:s-heat-balance}
k_{eff}\, t\,\frac{1}{r}\frac{d}{dr}\left( r\frac{dT}{dr} \right) + q - 2\varepsilon\sigma\left( T^{4} - T_{0}^{4} \right) = 0,\quad\quad T'(0) = 0,\quad T(R) = T_{0}.
\end{equation}
Here T\textsubscript{0} = \SI{298}{\kelvin} is the temperature of the steel plate and the
surroundings, \ensuremath{\sigma} is the Stefan--Boltzmann constant, and \ensuremath{\varepsilon} is the
effective broadband emissivity of the film in the mid-infrared. The
factor of two accounts for radiation from both faces of the film. The
power released through the interband transitions is negligible in this
balance; convection is discussed below. Without the radiation term, the
solution is parabolic, and the area-averaged temperature rise is half
the rise at the centre:
\begin{equation}
\label{eq:s-mean-temperature}
\left\langle T - T_{0} \right\rangle = \frac{Q}{8\pi k_{eff}\, t}.
\end{equation}
We solve Eq. \eqref{eq:s-heat-balance} numerically using a finite-volume method. The film is
divided into 400 concentric rings. For each ring we balance the absorbed
power, the heat conducted to and from the neighbouring rings, and the
radiation from both faces; the outermost ring exchanges heat with the
steel plate at T\textsubscript{0}. The resulting system of nonlinear equations for the
ring temperatures is solved by Newton iteration. Without radiation, the
numerical solution reproduces Eq. \eqref{eq:s-mean-temperature} to better than \SI{0.1}{\percent}. The
conductivity k\_eff is adjusted so that the area-averaged film
temperature equals \SI{80}{\celsius}, the temperature of the heated film whose
emission intensity matches that of the laser-illuminated film (Fig.~\ref{fig:emission}).
For this estimate, the area-averaged film temperature is assumed to
equal the heated-reference temperature of \SI{80}{\celsius}. The power conducted to
the steel plate and the net radiative loss are
\begin{equation}
\label{eq:s-heat-losses}
P_{edge} = - 2\pi R\, k_{eff}\, t\, T'(R),\quad\quad P_{rad} = 4\pi\varepsilon\sigma\int_{0}^{R}\left\lbrack T(r)^{4} - T_{0}^{4} \right\rbrack r\, dr
\end{equation}
and satisfy P\_edge + P\_rad = Q.

For \ensuremath{\varepsilon} = 0.8, the temperature decreases from about \SI{133}{\celsius} at the centre
of the film to room temperature at the edge (Fig.~\ref{fig:s-temperature}). About \SI{140}{\milli\watt}
(\SI{94}{\percent}) of the absorbed power is released via thermal conductivity to the
steel plate, and \SI{9.6}{\milli\watt} (\SI{6}{\percent}) via net thermal radiation. For
emissivities between 0.3 and 1, the radiative loss ranges from \SIrange[range-phrase={ to }]{3.6}{12}{\milli\watt}. Convection in air with a heat-transfer coefficient up to \SI{10}{\watt\per\square\metre\per\kelvin} would remove at most a further \SI{9}{\percent}. Thermal conductivity is
therefore the main channel of energy release.

The fitted conductivity, k\_eff \ensuremath{\approx} \SI{1e3}{\watt\per\metre\per\kelvin}, is high for a
random CNT network. According to Eq. \eqref{eq:s-mean-temperature} it scales as Q/t, and it would
be lower if the steel plate were heated by the laser. Within the assumed
emissivity range and temperature constraint, conduction remains the
dominant heat-removal mechanism.

\begin{minipage}{\linewidth}
\manuscriptfigure[width=\linewidth]{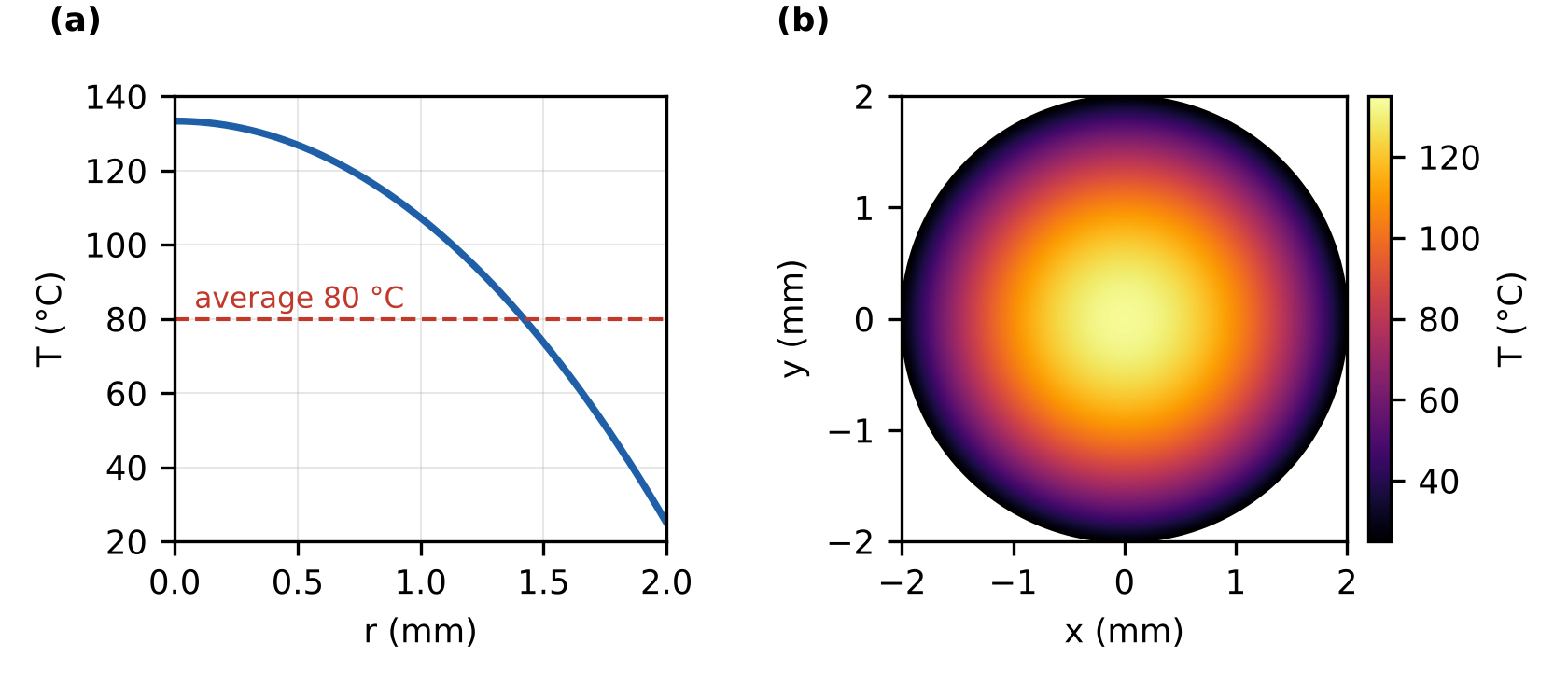}
\captionof{figure}{Calculated temperature distribution of the uniformly illuminated
suspended CNT film for \SI{150}{\milli\watt} absorbed power, a radius of \SI{2}{\milli\metre}, a
thickness of \SI{100}{\nano\metre} and a broadband emissivity of 0.8. The edge is held
at \SI{25}{\celsius}, and the conductivity is fitted to an area-averaged temperature
of \SI{80}{\celsius}. a) Radial temperature profile; the dashed line indicates the
mean temperature. b) Corresponding temperature map.}
\label{fig:s-temperature}
\end{minipage}

\end{document}